\documentclass[aps,pra,twocolumn,superscriptaddress,amsmath,amssymb,floatfix,nofootinbib]{revtex4}
\usepackage[T1]{fontenc}
\usepackage{bm}
\usepackage{graphicx}
\usepackage{dcolumn}
\usepackage{booktabs}
\usepackage{xcolor}
\usepackage{microtype}
\usepackage[colorlinks=true,linkcolor=blue!55!black,citecolor=blue!55!black,urlcolor=blue!55!black]{hyperref}

\newcommand{\Rb}{\mathcal{R}}
\newcommand{\rhoGR}{\rho_{\rm GR}}
\newcommand{\rhofR}{\rho^{f(R)}}
\newcommand{\rhoM}{\rho^{(M)}}
\newcommand{\ndot}{n^\mu\partial_\mu}

\begin{document}

\title{New Perspective on Warp Drive Spacetimes: Energy Redistribution in $f(R)$ Gravity}

\author{B.~V.~S.~Manish}
\email{manish2at3234@gmail.com}
\affiliation{Department of Physics, Lovely Professional University, Phagwara, Punjab 144411, India}

\author{Mohammad Umar}
\email{mohd.umar@opc.iitd.ac.in}
\email{aliphysics110@gmail.com}
\affiliation{Optics and Photonics Centre, Indian Institute of Technology Delhi, New Delhi 110016, India}

\author{V.~K.~Sharma}
\email{vipin.33912@lpu.co.in}
\affiliation{Department of Physics, Lovely Professional University, Phagwara, Punjab 144411, India}
\affiliation{International Center for High Energy Physics and Applications, Lovely Professional University, Phagwara, Punjab 144411, India}


\begin{abstract}
We examine the influence of modified gravitational dynamics on the energy-density distribution of the Alcubierre warp-drive spacetime in metric $f(R)$ gravity. We consider  the Starobinsky model and  derive a closed-form expression for the curvature contribution, which is exactly linear in $\alpha$, and evaluate the resulting energy budget numerically and in the thin-wall limit. The curvature term changes sign across the bubble wall and controls the matter distribution once the scalaron's Compton wavelength is no longer small compared with the wall thickness, $|\alpha|\sigma^2\gtrsim 7\times10^{-3}$. For $\alpha>0$ the wall can be supported by positive energy density, but exotic matter appears in shells on either side of it. For $\alpha<0$ the wall becomes more exotic. No value of $\alpha$ makes the Eulerian matter energy density non-negative everywhere, and the net matter energy becomes positive only on the tachyonically unstable branch of the theory. Quadratic curvature corrections thus change how much exotic matter a warp bubble needs and where it sits, but not whether it is needed.
\end{abstract}

\maketitle

\section{Introduction}\label{sec:intro}

The possibility of moving across large distances by shaping spacetime, rather than by moving through it, has a long history within general relativity (GR). Once a metric is allowed to be designed for a purpose, GR permits geometries with unusual causal properties. G\"odel's rotating universe~\cite{Godel} was the first explicit example of a spacetime containing closed timelike curves, and similar behavior was later found for rotating cylinders~\cite{Tipler} and for traversable wormholes arranged as time machines~\cite{MTY}. These examples prompted the question of whether physics forbids such constructions, which Hawking formulated as the chronology protection conjecture~\cite{Hawking}.

Two geometries stand out because they allow effectively faster-than-light travel without any local violation of the light-cone structure: the Alcubierre warp drive~\cite{Alcubierre} and the Krasnikov tube~\cite{EverettRomanKT,Krasnikov,Gravel}. In Alcubierre's construction a spacecraft sits at rest inside a compact bubble of nearly flat spacetime, while space contracts ahead of the bubble and expands behind it. The spacecraft never leaves its local light cone, yet the bubble as a whole can move at any speed relative to distant observers. The Krasnikov tube instead uses the outbound journey to build a tunnel through which the return journey is superluminal.

The Alcubierre metric is written down first, and the stress--energy tensor required to support it is then read off from the Einstein equations. The answer is well known: the energy density measured by observers at rest in the spatial slices is negative, so the weak and null energy conditions are violated~\cite{Alcubierre,LoboVisser,Santiago}. Negative energy densities are not excluded in quantum field theory~\cite{EGJ,Ford78,Kuo,PfenningThesis,Hotta}, but they are strongly restricted. Pfenning and Ford showed that quantum inequalities force the bubble wall to be extremely thin, of order $10^{2}\,L_{\rm P}\,v_s$ with $L_{\rm P}$ the Planck length, so that a bubble of radius $100$\,m would need a negative energy of order $10^{32}\,v_s\,M_\odot$~\cite{PfenningFord}. Van Den Broeck reduced this to a few solar masses by shrinking the outer surface of the bubble while keeping its interior volume large~\cite{VanDenBroeck}. Related work studied quantum effects and semiclassical instabilities~\cite{Hiscock,Finazzi}, causality~\cite{Everett,Low,Shoshany,Sajeendran}, the view from inside the bubble~\cite{Clark}, zero-expansion and Newtonian warp drives~\cite{Natario,NatarioNewton}, linearized warp drives~\cite{LoboVisser}, the ADM mass~\cite{Schuster}, numerical evolution and gravitational-wave signatures~\cite{Clough}, and proposals involving extra dimensions~\cite{Obousy}. Reviews are available in Refs.~\cite{FordRomanSciAm,LoboExotic,Long,EverettRomanBook,AlcubierreLobo,LoboBook,SantosReview}, and further developments are reported in Refs.~\cite{GonzalezDiaz,White,Jusufi,Barcelo,Helmerich,Fuchs,SantosMatching}.

A second line of work asks which matter could support a warp bubble. Pressureless dust cannot~\cite{SantosDust}; perfect fluids and charged dust can do so only under special conditions and do not remove the energy-condition violations in general~\cite{SantosFluid,SantosCharged}. Several authors have constructed warp-like solitons with non-negative Eulerian energy density, using wavelet-shaped geometries~\cite{Segman}, hyperbolic shift vectors in Einstein--Maxwell--plasma theory~\cite{Lentz}, subluminal spherically symmetric configurations~\cite{Bobrick,Fuchs}, hidden geometric structures in the $3+1$ decomposition~\cite{FellHeisenberg}, or a de~Sitter background~\cite{Garattini}. These constructions have to be read alongside general results showing that superluminal travel requires negative energy densities~\cite{Olum} and that generic warp drives violate the null energy condition~\cite{Santiago}.

Almost all of this work has been done within GR; an exception is the analysis of the Alcubierre metric in conformal gravity~\cite{Varieschi}. Santiago, Schuster, and Visser have also noted that, in any metric theory, physically reasonable warp drives violate the purely geometric null and timelike convergence conditions~\cite{Santiago}; how the required matter content itself changes in a specific modified theory has not been worked out. Modified theories of gravity change the relation between geometry and matter, so it is natural to ask whether they also change the matter content needed for a warp bubble. Among them, metric $f(R)$ gravity, in which the Einstein--Hilbert Lagrangian $R$ is replaced by a function $f(R)$ of the Ricci scalar~\cite{SotiriouFaraoni,DeFeliceTsujikawa}, is the simplest and best studied. Its prototype is the quadratic model $f(R)=R+\alpha R^2$ introduced by Starobinsky~\cite{Starobinsky80}, where $\alpha$ has dimensions of length squared. The extra curvature terms can be moved to the right-hand side of the field equations and interpreted as an effective stress--energy tensor, which changes the energy conditions inferred for the matter sector~\cite{SantosEC}.

In this paper we keep the Alcubierre geometry unchanged and ask how the matter needed to support it changes in Starobinsky gravity. We stress that the geometry is prescribed, as in Alcubierre's original analysis, and is not obtained as a self-consistent solution of the $f(R)$ field equations for a given matter model and dynamical scalaron; the question we answer is which matter distribution the field equations then demand. This approach is reliable as long as the curvature corrections remain perturbative, a condition we quantify in Sec.~\ref{sec:discussion}. The central point is structural. Since the metric is prescribed, the Einstein tensor---and therefore the total effective energy density---is the same as in GR, exactly and for every $f(R)$. The curvature corrections cannot create or destroy this total; they only redistribute it between matter and geometry. We make this statement quantitative. We derive a closed-form expression for the curvature-induced energy density in the Starobinsky model, give its fully expanded form in terms of the bubble shape function, and evaluate the resulting matter distribution and energy budget for Alcubierre's parameters. We also derive thin-wall scaling laws that show which combinations of $\alpha$, wall thickness, and bubble speed control the effect, and we compare them with the range of $\alpha$ in which the theory is well behaved and with laboratory bounds.

The paper is organized as follows. Section~\ref{sec:framework} introduces the Alcubierre metric and the field equations of $f(R)$ gravity and gives the curvature of the warp geometry. Section~\ref{sec:energy} derives the energy budget of Eulerian observers and the curvature-induced energy density of the Starobinsky model. Section~\ref{sec:results} presents the numerical results. Section~\ref{sec:discussion} discusses the admissible range of $\alpha$, the thin-wall scaling laws, and physical scales, and Sec.~\ref{sec:conclusion} summarizes our conclusions. Throughout, Greek indices run from 0 to 3, Latin indices from 1 to 3, the metric signature is $(-,+,+,+)$, and $c=1$.

\section{Warp geometry and $f(R)$ field equations}\label{sec:framework}

We use the $3+1$ formalism, in which spacetime is foliated by spacelike hypersurfaces $\Sigma_t$ of constant coordinate time~\cite{Gourgoulhon}. The line element is
\begin{equation}
ds^2=-\left(N^2-\beta_i\beta^i\right)dt^2+2\beta_i\,dx^i dt+\gamma_{ij}\,dx^idx^j,\label{eq:ADM}
\end{equation}
where $N$ is the lapse function, $\beta^i$ the shift vector, and $\gamma_{ij}$ the spatial metric induced on $\Sigma_t$. We denote the lapse by $N$, rather than the more common $\alpha$, to avoid confusion with the Starobinsky coupling. The lapse and shift can be chosen freely, and $\gamma_{ij}$ is positive definite on every slice; together with the existence of a global foliation this makes the spacetime globally hyperbolic~\cite{Gourgoulhon}.

\begin{figure*}[t]
\centering
\includegraphics[width=\textwidth]{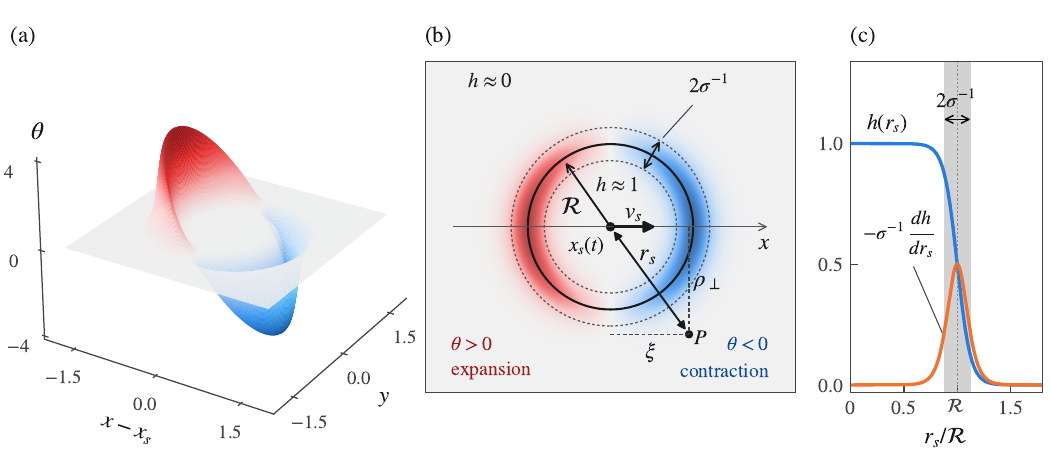}
\caption{Geometry of the Alcubierre warp bubble. (a) Expansion $\theta$ of the Eulerian observers, Eq.~\eqref{eq:theta}, in the plane $z=0$ for $v_s=1$, $\Rb=1$, and $\sigma=8$. Space expands ($\theta>0$) on the trailing side of the wall and contracts ($\theta<0$) on the leading side, whereas $\theta$ vanishes in the flat interior and exterior of the bubble. (b) Cross section of the bubble in the plane $z=0$, with the lengths used in the text. The center $x_s(t)$ moves along the $x$ axis with velocity $v_s$. The solid circle is the nominal radius $r_s=\Rb$, and the dotted circles at $\Rb\pm\sigma^{-1}$ bound the wall, of thickness about $2\sigma^{-1}$. For a point $P$, $r_s$ is its distance from the center, $\xi=x-x_s$ its distance along the line of motion, and $\rho_\perp=(y^2+z^2)^{1/2}$ its distance from that line. The flat interior ($h\approx1$) carries the spacecraft and the flat exterior ($h\approx0$) is at rest. The colors show the sign of $\theta$ (red: expansion, blue: contraction); the wall is drawn with $\sigma\Rb=5$ so that it is clearly visible. (c) Shape function $h(r_s)$, Eq.~\eqref{eq:shape}, and its slope scaled by the wall thickness, $-\sigma^{-1}dh/dr_s$, for $\sigma\Rb=8$; both quantities are dimensionless. The gray band marks the wall, $|r_s-\Rb|\le\sigma^{-1}$, and $h=\tfrac12$ at $r_s=\Rb$.}
\label{fig:theta}
\end{figure*}

The Alcubierre spacetime~\cite{Alcubierre} has unit lapse, flat spatial slices, and a shift directed along the line of motion,
\begin{equation}
N=1,\quad \beta^1=-v_s(t)\,h(r_s),\quad \beta^2=\beta^3=0,\quad \gamma_{ij}=\delta_{ij},\label{eq:choice}
\end{equation}
so that
\begin{equation}
ds^2=-dt^2+\left[dx-v_s(t)\,h(r_s)\,dt\right]^2+dy^2+dz^2 .\label{eq:Alc}
\end{equation}
The center of the bubble follows the trajectory $x_s(t)$ with velocity $v_s=dx_s/dt$, and
\begin{equation}
r_s=\sqrt{\left[x-x_s(t)\right]^2+y^2+z^2}\label{eq:rs}
\end{equation}
is the distance from it. We call $h(r_s)$ the shape function, reserving the letter $f$ for the gravitational Lagrangian, and use Alcubierre's choice
\begin{equation}
h(r_s)=\frac{\tanh\left[\sigma(r_s+\Rb)\right]-\tanh\left[\sigma(r_s-\Rb)\right]}{2\tanh(\sigma\Rb)} .\label{eq:shape}
\end{equation}
Here $\Rb$ is the bubble radius, written in calligraphic type so that $R$ always denotes the Ricci scalar, and $\sigma$ sets the inverse thickness of the bubble wall. The shape function equals one at the center and vanishes far away. It is close to one inside the bubble ($r_s\lesssim\Rb-\sigma^{-1}$) and close to zero outside it ($r_s\gtrsim\Rb+\sigma^{-1}$), so that both regions are nearly flat, and it changes rapidly within the wall, $|r_s-\Rb|\lesssim\sigma^{-1}$, where all the curvature is concentrated. At the nominal radius $h(\Rb)\simeq\tfrac12$, and the slope $|dh/dr_s|$ is largest there, with value close to $\sigma/2$, so the wall has an effective thickness of about $2\sigma^{-1}$.

The natural observers in this geometry are the Eulerian observers, whose four-velocity $n^\mu$ is the unit normal to $\Sigma_t$. Writing $\beta\equiv v_s h(r_s)=-\beta^1$ for brevity, we have
\begin{equation}
n^\mu=\left(1,\beta,0,0\right),\qquad n_\mu=\left(-1,0,0,0\right).\label{eq:n}
\end{equation}
Because $N=1$, these observers are in free fall: their worldlines are timelike geodesics, and their proper time equals coordinate time. Observers inside the bubble ($h=1$) move with the bubble, while those far away ($h=0$) are at rest. Since the spatial slices are flat, the geometry is encoded entirely in their extrinsic curvature,
\begin{equation}
K_{ij}=\frac{1}{2N}\left(D_i\beta_j+D_j\beta_i-\partial_t\gamma_{ij}\right)=\frac12\left(\partial_i\beta_j+\partial_j\beta_i\right),\label{eq:Kij}
\end{equation}
where $D_i$ is the covariant derivative of $\gamma_{ij}$, which reduces to $\partial_i$ here. The expansion of the Eulerian congruence, $\theta\equiv\nabla_\mu n^\mu=-K$ with $K=\gamma^{ij}K_{ij}$, is
\begin{equation}
\theta=\partial_x\beta=v_s\,\frac{x-x_s(t)}{r_s}\,\frac{dh}{dr_s} .\label{eq:theta}
\end{equation}
Since $dh/dr_s\le0$, a bubble moving in the $+x$ direction has $\theta>0$ behind it and $\theta<0$ ahead of it. This is the expansion--contraction pattern that drives the bubble. Both lobes sit on the wall, where $|dh/dr_s|$ peaks at about $\sigma/2$, and $\theta$ vanishes inside and outside.

Figure~\ref{fig:theta} collects these ingredients. Panel (a) shows the expansion~\eqref{eq:theta} as a surface over the plane $z=0$ for Alcubierre's parameters $\Rb=1$, $\sigma=8$, and $v_s=1$. The surface is flat over the interior and the exterior of the bubble and develops two sharp lobes of opposite sign on the wall: a positive lobe on the trailing side ($x<x_s$) and a negative lobe on the leading side ($x>x_s$). Their height, $|\theta|_{\max}\simeq v_s\sigma/2=4$, grows linearly with both the speed of the bubble and the sharpness of its wall. Because $\theta$ is proportional to $(x-x_s)/r_s$, the lobes are largest on the line of motion and vanish in the equatorial plane $x=x_s$, where the wall neither expands nor contracts. Panel (b) is a schematic cross section of the same configuration that defines the quantities used throughout the paper. The bubble center $x_s(t)$ moves along the $x$ axis with velocity $v_s$. The solid circle marks the nominal radius $\Rb$, the dotted circles at $\Rb\pm\sigma^{-1}$ bound the wall, and the colors indicate the expanding (red) and contracting (blue) parts of the wall. For an arbitrary point $P$, the figure shows its distance $r_s$ from the center, which is the argument of the shape function, together with its components $\xi=x-x_s$ along the direction of motion and $\rho_\perp=(y^2+z^2)^{1/2}$ perpendicular to it, with $r_s^2=\xi^2+\rho_\perp^2$. These two components enter all the explicit expressions of Sec.~\ref{sec:energy}. Panel (c) shows the shape function~\eqref{eq:shape} and its slope as functions of $r_s$. The shape function stays at $h=1$ up to the inner edge of the wall, falls through $h=\tfrac12$ at $r_s=\Rb$, and reaches zero at the outer edge, while its slope, rescaled by the wall thickness, is a narrow peak of height $\tfrac12$ centered on $r_s=\Rb$ and of width about $2\sigma^{-1}$ (gray band). Every curvature quantity in this paper is built from $h$ and its derivatives, so all of them are confined to this band.

The dynamics is that of metric $f(R)$ gravity, with action~\cite{SotiriouFaraoni,DeFeliceTsujikawa}
\begin{equation}
S=\frac{1}{2\kappa^2}\int d^4x\sqrt{-g}\,f(R)+\int d^4x\sqrt{-g}\,\mathcal{L}_M\left(g_{\mu\nu},\Psi_M\right),\label{eq:action}
\end{equation}
where $\kappa^2=8\pi G$ and $\Psi_M$ denotes the matter fields. Varying with respect to $g^{\mu\nu}$ gives
\begin{equation}
FR_{\mu\nu}-\frac12 fg_{\mu\nu}-\nabla_\mu\nabla_\nu F+g_{\mu\nu}\Box F=\kappa^2T^{(M)}_{\mu\nu},\label{eq:fieldeq}
\end{equation}
with $F\equiv df/dR$, $\Box\equiv g^{\mu\nu}\nabla_\mu\nabla_\nu$, and $T^{(M)}_{\mu\nu}=-(2/\sqrt{-g})\,\delta(\sqrt{-g}\mathcal{L}_M)/\delta g^{\mu\nu}$. Adding and subtracting the Einstein tensor $G_{\mu\nu}=R_{\mu\nu}-\frac12g_{\mu\nu}R$, the field equations take the Einstein-like form
\begin{equation}
G_{\mu\nu}=\kappa^2\left(T^{(M)}_{\mu\nu}+T^{f(R)}_{\mu\nu}\right)\equiv\kappa^2T^{\rm eff}_{\mu\nu},\label{eq:Einsteinlike}
\end{equation}
where the curvature terms have been collected into
\begin{align}
\kappa^2T^{f(R)}_{\mu\nu}={}&\tfrac12g_{\mu\nu}(f-R)+\nabla_\mu\nabla_\nu F\nonumber\\
&-g_{\mu\nu}\Box F+(1-F)R_{\mu\nu}.\label{eq:TfR}
\end{align}
In GR, $f=R$ and $F=1$, so $T^{f(R)}_{\mu\nu}$ vanishes. Diffeomorphism invariance of the matter action implies $\nabla^\mu T^{(M)}_{\mu\nu}=0$, and the contracted Bianchi identity implies $\nabla^\mu G_{\mu\nu}=0$; together they show that $T^{f(R)}_{\mu\nu}$ is conserved on its own. It can therefore be treated as a separate, conserved energy component, but it is a property of the geometry and need not satisfy any energy condition.

For the metric~\eqref{eq:Alc} the nonvanishing components of the Einstein tensor are
\begin{align}
G_{00}={}&-\tfrac14\left(1+3\beta^2\right)\left(\beta_{,y}^2+\beta_{,z}^2\right)-\beta\left(\beta_{,yy}+\beta_{,zz}\right),\label{eq:G00}\\
G_{01}={}&\tfrac34\beta\left(\beta_{,y}^2+\beta_{,z}^2\right)+\tfrac12\left(\beta_{,yy}+\beta_{,zz}\right),\label{eq:G01}\\
G_{0a}={}&-\tfrac12\beta_{,xa}-\tfrac12\beta\left(2\beta_{,x}\beta_{,a}+\beta\beta_{,xa}+\beta_{,ta}\right),\\
G_{11}={}&-\tfrac34\left(\beta_{,y}^2+\beta_{,z}^2\right),\label{eq:G11}\\
G_{1a}={}&\tfrac12\left(2\beta_{,x}\beta_{,a}+\beta\beta_{,xa}+\beta_{,ta}\right),\\
G_{22}={}&-\mathcal{D}+\tfrac14\left(\beta_{,y}^2-\beta_{,z}^2\right),\\
G_{33}={}&-\mathcal{D}-\tfrac14\left(\beta_{,y}^2-\beta_{,z}^2\right),\\
G_{23}={}&\tfrac12\beta_{,y}\beta_{,z},\label{eq:G23}
\end{align}
where $a\in\{2,3\}$ labels the transverse directions $y,z$, commas denote partial derivatives, and $\mathcal{D}\equiv\beta_{,tx}+\beta\beta_{,xx}+\beta_{,x}^2$. The Ricci scalar is
\begin{align}
R&=2\beta_{,tx}+2\beta\beta_{,xx}+2\beta_{,x}^2+\tfrac12\left(\beta_{,y}^2+\beta_{,z}^2\right)\nonumber\\
&=K_{ij}K^{ij}+\theta^2+2\,\ndot\theta .\label{eq:Ricci}
\end{align}
The second line follows from the Gauss--Codazzi relations for flat slices with unit lapse and makes clear that the curvature is generated entirely by the extrinsic curvature of the slices. These expressions are purely geometric, so they hold in GR and in $f(R)$ gravity alike. We derived them with computer algebra and checked all of them, together with every result of Sec.~\ref{sec:energy}, against a direct finite-difference evaluation of the curvature of the metric~\eqref{eq:Alc} for a moving bubble.

\section{Energy budget of Eulerian observers}\label{sec:energy}

The matter energy density measured by an Eulerian observer is $\rhoM\equiv T^{(M)}_{\mu\nu}n^\mu n^\nu$. Contracting Eq.~\eqref{eq:Einsteinlike} twice with $n^\mu$ gives the total effective energy density,
\begin{equation}
\rho^{\rm eff}\equiv T^{\rm eff}_{\mu\nu}n^\mu n^\nu=\frac{1}{\kappa^2}\left(G_{00}+2\beta G_{01}+\beta^2G_{11}\right).\label{rho_GR}
\end{equation}
Substituting Eqs.~\eqref{eq:G00}, \eqref{eq:G01}, and \eqref{eq:G11}, the terms containing second derivatives cancel between $G_{00}$ and $2\beta G_{01}$, and the terms of order $\beta^2(\beta_{,y}^2+\beta_{,z}^2)$ cancel among all three contributions, giving
\begin{align}
\rho^{\rm eff}&=-\frac{\beta_{,y}^2+\beta_{,z}^2}{32\pi G}\nonumber\\
&=-\frac{v_s^2}{32\pi G}\,\frac{y^2+z^2}{r_s^2}\left(\frac{dh}{dr_s}\right)^2\equiv\rhoGR .\label{eq:rhoGR}
\end{align}
The right-hand side is exactly Alcubierre's result~\cite{Alcubierre,LoboVisser}, which we denote by $\rhoGR$, because the modification of gravity enters only through the right-hand side of Eq.~\eqref{eq:Einsteinlike}, while the left-hand side is fixed by the prescribed metric.

The matter energy density is what remains once the $f(R)$ curvature contribution has been subtracted from the fixed total:
\begin{equation}
\rhoM=\rhoGR-\rhofR .\label{eq:budget}
\end{equation}
This equation is the precise meaning of energy redistribution. Modified gravity does not change the total amount of effective energy that the warp bubble needs, which is negative and fixed by the geometry. It only changes how this total is divided between matter and geometry. Where $\rhofR$ is more negative than $\rhoGR$, the curvature sector supplies more than the required negative energy, and matter must have positive energy density there. Where $\rhofR>\rhoGR$, matter must have negative energy density. In particular, $\rhoGR$ vanishes inside and outside the bubble and along the axis of motion, $y=z=0$, so any region there with $\rhofR>0$ requires exotic matter, even though GR requires none at all.

To evaluate $\rhofR$ we contract Eq.~\eqref{eq:TfR} with $n^\mu n^\nu$ and use $g_{\mu\nu}n^\mu n^\nu=-1$:
\begin{align}
\kappa^2\rhofR={}&-\tfrac12(f-R)+n^\mu n^\nu\nabla_\mu\nabla_\nu F+\Box F\nonumber\\
&+(1-F)R_{\mu\nu}n^\mu n^\nu .\label{eq:rhofR_general}
\end{align}
Two simplifications make this expression tractable. First, decomposing $g^{\mu\nu}=-n^\mu n^\nu+\gamma^{\mu\nu}$ and using that the Eulerian observers are geodesic, one finds for any scalar $\Phi$
\begin{equation}
n^\mu n^\nu\nabla_\mu\nabla_\nu\Phi+\Box\Phi=\nabla^2\Phi-\theta\,\ndot\Phi,\label{eq:identity}
\end{equation}
where $\nabla^2=\partial_x^2+\partial_y^2+\partial_z^2$ is the flat Laplacian of the spatial slices. Second, the definition of $G_{\mu\nu}$ gives $R_{\mu\nu}n^\mu n^\nu=\kappa^2\rhoGR-R/2$. For the Starobinsky model, $f=R+\alpha R^2$ and $F=1+2\alpha R$, Eq.~\eqref{eq:rhofR_general} then reduces to
\begin{align}
\rhofR=\frac{\alpha}{8\pi G}\Big[&\tfrac12R^2-16\pi G\,\rhoGR\,R\nonumber\\
&+2\nabla^2R-2\theta\,\ndot R\Big],\label{eq:rhofR}
\end{align}
with $\ndot=\partial_t+\beta\,\partial_x$. For a bubble moving at constant velocity, $x_s=v_st$, the time derivative can be traded for a spatial one, giving $\ndot=-v_s(1-h)\,\partial_x$.

Equation~\eqref{eq:rhofR} is exact, and three of its properties shape everything that follows. The first is that it is exactly linear in $\alpha$. The geometry, and with it $R$, $\theta$, and $\rhoGR$, does not depend on $\alpha$, so $\alpha$ only sets the amplitude of $\rhofR$; reversing its sign reverses $\rhofR$ at every point. The second concerns the dependence on the bubble speed. Since $R$ and $\rhoGR$ are proportional to $v_s^2$, and $\theta$ and $\ndot$ to $v_s$, the Laplacian term is of order $\alpha v_s^2$ while the other three terms are of order $\alpha v_s^4$. The ratio $\rhofR/\rhoGR$ is therefore independent of $v_s$ at small speeds: slow bubbles experience the same local redistribution as fast ones. The third property concerns the integrated energy. The Laplacian term is a total divergence, and $R$ falls off exponentially away from the wall, so this term integrates to zero over any spatial slice. It moves energy from one place to another without changing the total. The integrated curvature energy $E_{f(R)}=\int\rhofR\,d^3x$ therefore comes only from the $v_s^4$ terms, whereas $E_{\rm GR}=\int\rhoGR\,d^3x$ is of order $v_s^2$. As a consequence, the effect of $\alpha$ on the total matter energy is suppressed at small speeds, while its effect on the local distribution is not.

For explicit calculations it is useful to write Eq.~\eqref{eq:rhofR} directly in terms of the shape function. Let $\xi\equiv x-x_s(t)$ and $\rho_\perp^2\equiv y^2+z^2=r_s^2-\xi^2$, and let primes denote derivatives with respect to $r_s$. For constant $v_s$ the expansion and the Ricci scalar are
\begin{align}
\theta={}&\frac{v_s\,\xi}{r_s}\,h',\label{eq:thetaexp}\\
R={}&\frac{v_s^2}{2r_s^3}\Big[4r_s(h-1)\,\xi^2h''+4(h-1)\,\rho_\perp^2h'\nonumber\\
&\qquad+r_s\left(r_s^2+3\xi^2\right)h'^2\Big].\label{eq:Rexplicit}
\end{align}
Substituting into Eq.~\eqref{eq:rhofR} and using the axisymmetric form of the Laplacian gives
\begin{equation}
\rhofR=\frac{\alpha}{8\pi G}\left[v_s^2\,\mathcal{A}(\xi,r_s)+v_s^4\,\mathcal{B}(\xi,r_s)\right].\label{eq:rhofRexpanded}
\end{equation}
The function $\mathcal{A}$ comes from the Laplacian term alone and reads
\begin{align}
\mathcal{A}={}&\frac{2\left(r_s^2+5\xi^2\right)}{r_s^2}\,h''^2+\frac{2\left(r_s^2+7\xi^2\right)}{r_s^2}\,h'h'''\nonumber\\
&+\frac{8\left(2r_s^2+\xi^2\right)}{r_s^3}\,h'h''+\frac{6\left(r_s^2-3\xi^2\right)}{r_s^4}\,h'^2\nonumber\\
&+(h-1)\bigg[\frac{4\xi^2}{r_s^2}\,h^{(4)}+\frac{4\left(r_s^2+\xi^2\right)}{r_s^3}\,h'''\nonumber\\
&\qquad+\frac{8\left(r_s^2-3\xi^2\right)}{r_s^4}\,h''-\frac{8\left(r_s^2-3\xi^2\right)}{r_s^5}\,h'\bigg],\label{eq:Aexp}
\end{align}
while $\mathcal{B}$ collects the remaining three terms,
\begin{align}
\mathcal{B}={}&\frac{\left(r_s^2+3\xi^2\right)\left(3r_s^2+\xi^2\right)}{8r_s^4}\,h'^4\nonumber\\
&+(h-1)\left[\frac{2\rho_\perp^2\left(r_s^2-4\xi^2\right)}{r_s^5}\,h'^3-\frac{8\xi^4}{r_s^4}\,h'^2h''\right]\nonumber\\
&+(h-1)^2\bigg[\frac{2\xi^4}{r_s^4}\,h''^2-\frac{4\xi^4}{r_s^4}\,h'h'''\nonumber\\
&\qquad-\frac{8\xi^2\rho_\perp^2}{r_s^5}\,h'h''+\frac{2\rho_\perp^2\left(r_s^2+5\xi^2\right)}{r_s^6}\,h'^2\bigg].\label{eq:Bexp}
\end{align}
Combining with Eq.~\eqref{eq:budget}, the matter energy density needed to support the bubble is, explicitly,
\begin{equation}
\rhoM=-\frac{v_s^2\rho_\perp^2}{32\pi G\,r_s^2}\,h'^2-\frac{\alpha}{8\pi G}\left[v_s^2\mathcal{A}+v_s^4\mathcal{B}\right].\label{eq:rhoMexpanded}
\end{equation}
For $\alpha=0$ this reduces to Alcubierre's result~\eqref{eq:rhoGR}. Every term in $\mathcal{A}$ and $\mathcal{B}$ is even in $\xi$, so the curvature contribution is symmetric between the front and the back of the bubble, even though $\theta$ is antisymmetric. The fourth derivative $h^{(4)}$ appears only through the Laplacian term and is multiplied by $(h-1)$, so it does not contribute inside the bubble. Equations~\eqref{eq:rhofRexpanded}--\eqref{eq:Bexp} agree with a direct evaluation of Eq.~\eqref{eq:rhofR_general} to the accuracy of the finite-difference check, and all numerical results below were obtained from them.

\section{Results for the Alcubierre bubble}\label{sec:results}

We now evaluate these expressions for Alcubierre's parameters, $\Rb=1$, $\sigma=8$, and $v_s=1$, on the slice $t=0$ where $x_s=0$. We use units $G=c=1$ and measure lengths in units of $\Rb$, so that $\alpha$ is measured in units of $\Rb^2$. The densities are axisymmetric about the line of motion, and we display them in the plane $z=0$. Integrated energies were computed with Gauss--Legendre quadrature in spherical coordinates centered on the bubble. They are converged to better than one part in $10^5$ for the net integrals and one part in $10^4$ for the separate positive and negative parts.

\begin{figure*}[t]
\centering
\includegraphics[width=\textwidth]{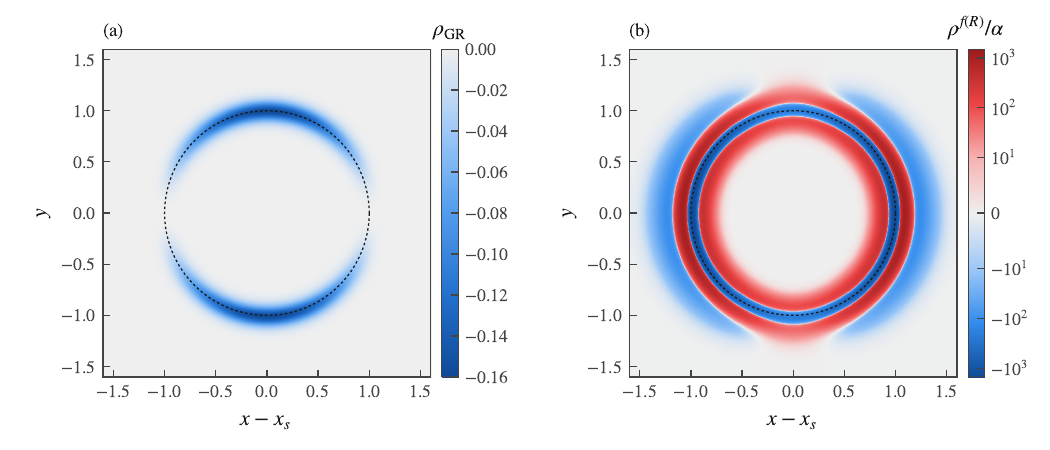}
\caption{(a) GR energy density $\rhoGR$, Eq.~\eqref{eq:rhoGR}, which is also the total effective energy density for any $f(R)$, and (b) curvature-induced energy density per unit coupling $\rhofR/\alpha$, Eq.~\eqref{eq:rhofR}, in the plane $z=0$ for $\Rb=1$, $\sigma=8$, $v_s=1$, and $G=1$. The dotted circle marks $r_s=\Rb$. Panel (b) uses a symmetric logarithmic color scale; since $\rhofR$ is linear in $\alpha$, the map for any $\alpha$ follows by rescaling, and $\alpha<0$ reverses its sign.}
\label{fig:maps}
\end{figure*}

\begin{figure}[t]
\centering
\includegraphics[width=\columnwidth]{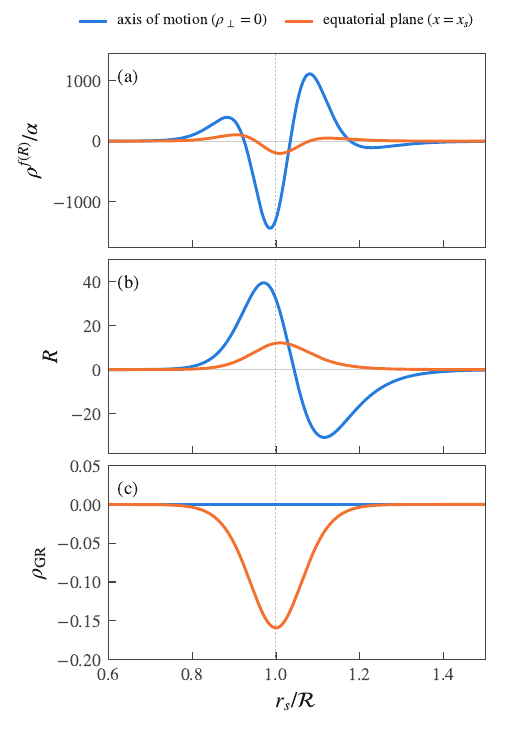}
\caption{Radial profiles along the axis of motion ($\rho_\perp=0$, blue) and in the equatorial plane ($x=x_s$, orange) as functions of the distance $r_s$ from the bubble center: (a) curvature-induced energy density per unit coupling $\rhofR/\alpha$, (b) Ricci scalar $R$, and (c) GR energy density $\rhoGR$, which vanishes identically on the axis. Parameters as in Fig.~\ref{fig:maps}; the dotted line marks the nominal wall radius $r_s=\Rb$.}
\label{fig:profiles}
\end{figure}

Figure~\ref{fig:maps}(a) shows the GR energy density~\eqref{eq:rhoGR} in the plane $z=0$. Since the total effective energy density is the same in every $f(R)$ theory, this map is also the total that any combination of matter and curvature must reproduce. The density is negative everywhere and is confined to a thin ring that follows the wall (dotted circle); the interior and exterior are white because $\rhoGR$ vanishes there. The ring is not uniform. It is darkest at the top and bottom of the panel, that is, in the equatorial plane $x=x_s$, and fades to zero towards the left and right, where the wall crosses the axis of motion. This is the effect of the factor $(y^2+z^2)/r_s^2$ in Eq.~\eqref{eq:rhoGR}. In three dimensions the negative energy therefore forms a torus around the direction of motion rather than a uniform shell. Its radial profile in the equatorial plane, a single negative dip centered on $r_s=\Rb$, is shown in Fig.~\ref{fig:profiles}(c), together with the vanishing profile on the axis. Its minimum is $\rhoGR\simeq-0.159$, in agreement with the estimate $-v_s^2\sigma^2/(128\pi)$ that follows from $|h'(\Rb)|\simeq\sigma/2$. Its integral is $E_{\rm GR}\simeq-0.2233$, close to the thin-wall value derived in Sec.~\ref{sec:discussion}.

The curvature-induced energy density per unit coupling, $\rhofR/\alpha$, is shown in Fig.~\ref{fig:maps}(b) on a symmetric logarithmic color scale, which is needed to display its large dynamic range. Instead of a single ring, the map shows a sequence of concentric layers that alternate in sign as one crosses the wall: a positive (red) layer just inside the wall, a negative (blue) layer on the wall itself, a second positive layer just outside it, and a broad, weak negative halo further out. In contrast to $\rhoGR$, these layers are strongest on the left and right of the panel, near the axis of motion, and weakest at the top and bottom, near the equatorial plane. The GR and curvature contributions are thus concentrated in complementary parts of the wall. Since $\rhofR$ is exactly proportional to $\alpha$, the map for any coupling follows from Fig.~\ref{fig:maps}(b) by a change of scale, and a negative coupling simply interchanges red and blue. The curvature contribution differs from $\rhoGR$ in two further ways. The first difference is its size. It ranges from $-1.44\times10^3$ to $+1.11\times10^3$, about four orders of magnitude more than $|\rhoGR|\le0.16$. The ratio of the peak magnitudes is close to $9\times10^3$, and it changes by less than 5\% between $v_s=0.1$ and $v_s=1$, as expected from the dominance of the Laplacian term. Hence the curvature sector dominates the decomposition~\eqref{eq:budget} once $|\alpha|$ exceeds about $10^{-4}$. The second difference is that $\rhofR$ takes both signs. Figure~\ref{fig:profiles} makes this quantitative by showing radial cuts through the maps along the two directions singled out above, the axis of motion (blue curves) and the equatorial plane (orange curves). Panel (a) shows $\rhofR/\alpha$. Moving outwards along the axis, $\rhofR/\alpha$ has a positive maximum of $394$ just inside the wall at $r_s\simeq0.88$, a deep negative minimum of $-1437$ at $r_s\simeq0.99$, a positive maximum of $1111$ at $r_s\simeq1.08$, and a weak negative tail with minimum $-108$ at $r_s\simeq1.23$. In the equatorial plane the structure is the same but weaker: a negative minimum of $-202$ at the wall flanked by positive maxima of $106$ and $51$. All of this structure lies within $|r_s-\Rb|\lesssim0.4$, and it is symmetric between the front and back of the bubble.

This layered structure follows from the shape of the Ricci scalar, which is shown along the same two directions in Fig.~\ref{fig:profiles}(b). On the axis, $R$ is positive on the inner part of the wall and negative on the outer part, with extremes $+39.4$ and $-30.8$. In the equatorial plane both terms of Eq.~\eqref{eq:Rexplicit} are non-negative, so $R\ge0$ there, with a maximum of $12.1$. The term $2\nabla^2R$, which dominates Eq.~\eqref{eq:rhofR}, is large and negative where $R$ has a sharp maximum and large and positive where $R$ has a sharp minimum or bends upwards at the edges of the wall. On the axis, the negative minimum of $\rhofR/\alpha$ therefore sits at the maximum of $R$ and the positive maximum near the minimum of $R$, which produces the alternating layers of Fig.~\ref{fig:maps}(b). Panel (c) of Fig.~\ref{fig:profiles} shows, for comparison, the GR density on the same scale of $r_s$. It is a single negative dip of depth $0.159$ in the equatorial plane and vanishes identically on the axis. Comparing panels (a) and (c) shows at a glance that, per unit coupling, the curvature contribution is about four orders of magnitude larger, that it changes sign several times across the wall, and that it is largest exactly where the GR density vanishes.

The positive and negative layers largely cancel in the integral. On the slice we find
\begin{equation}
E_{f(R)}=\int\rhofR\,d^3x\simeq48.75\,\alpha,\label{eq:EfRnum}
\end{equation}
compared with $+636.0\,\alpha$ and $-587.3\,\alpha$ for the separate positive and negative parts (for $\alpha>0$). The $v_s^2$ part, $\int\mathcal{A}\,d^3x$, vanishes to within one part in $10^9$ of these gross values, as required for a total divergence. Since $E_{f(R)}$ and $E_{\rm GR}$ have opposite signs for $\alpha>0$, positive $\alpha$ makes the net matter energy more negative, and negative $\alpha$ makes it less negative.

\begin{figure*}[t]
\centering
\includegraphics[width=\textwidth]{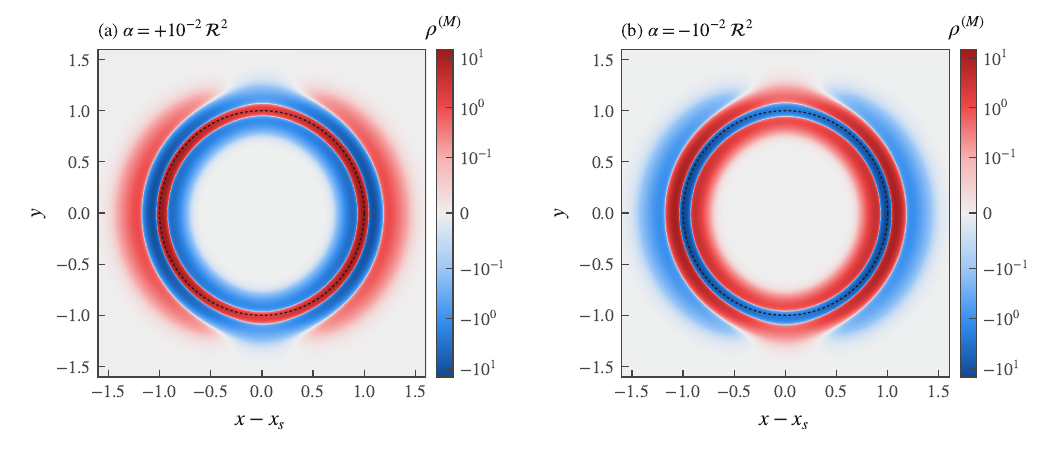}
\caption{Matter energy density $\rhoM=\rhoGR-\rhofR$ required to support the Alcubierre bubble for (a) $\alpha=+10^{-2}\,\Rb^2$ and (b) $\alpha=-10^{-2}\,\Rb^2$, in the plane $z=0$ with $\Rb=1$, $\sigma=8$, $v_s=1$, on a symmetric logarithmic color scale. Blue regions require negative (exotic) matter energy density. For $\alpha>0$ the wall is supported by positive energy density and the exotic matter is pushed into shells inside and outside it; for $\alpha<0$ the pattern is reversed.}
\label{fig:matter}
\end{figure*}

\begin{figure}[t]
\centering
\includegraphics[width=\columnwidth]{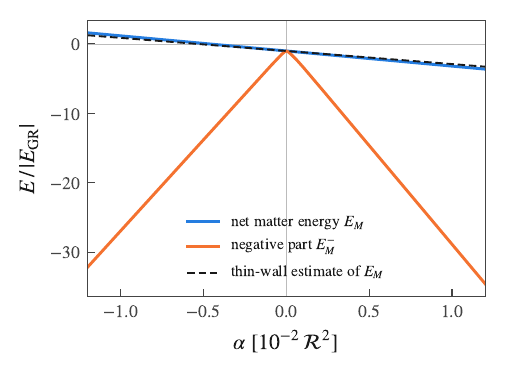}
\caption{Net matter energy $E_M$ and its negative part $E_M^-$, normalized to $|E_{\rm GR}|$, as functions of $\alpha$ for $\Rb=1$, $\sigma=8$, $v_s=1$. The dashed line is the thin-wall estimate~\eqref{eq:EMthin}. The net energy can change sign for $\alpha<0$, but the amount of negative matter energy grows with $|\alpha|$ for either sign.}
\label{fig:budget}
\end{figure}

The matter energy density follows from Eq.~\eqref{eq:budget} and is shown in Fig.~\ref{fig:matter} for $\alpha=\pm10^{-2}$, again in the plane $z=0$ and on a symmetric logarithmic scale, with red marking positive and blue negative (exotic) matter energy density. For $\alpha=+10^{-2}$ [Fig.~\ref{fig:matter}(a)] the wall itself is red: the matter that sits on the wall has positive energy density. It is enclosed by two blue rings, one just inside and one just outside the wall, where exotic matter is required, and by a weak red halo further out. For $\alpha=-10^{-2}$ [Fig.~\ref{fig:matter}(b)] the colors are reversed: a strongly exotic blue ring sits on the wall, flanked by red rings of positive matter energy. In both panels the matter density reaches magnitudes between $11$ and $14$, up to about ninety times the peak of $|\rhoGR|$, so at this coupling the GR torus of Fig.~\ref{fig:maps}(a) is no longer visible as a separate feature and the matter distribution is set almost entirely by the curvature sector. Table~\ref{tab:budget} lists, for several values of $\alpha$, the net matter energy $E_M=\int\rhoM\,d^3x$, its negative and positive parts $E_M^{\mp}=\int\rhoM\,\Theta(\mp\rhoM)\,d^3x$, and the extreme values of $\rhoM$, where $\Theta$ is the Heaviside function. Figure~\ref{fig:budget} shows $E_M$ and $E_M^-$, normalized to $|E_{\rm GR}|$, as continuous functions of $\alpha$ over the range $|\alpha|\le1.2\times10^{-2}$. The net matter energy (blue) is a straight line of gentle negative slope that passes through $-1$ at $\alpha=0$ and crosses zero at $\alpha\simeq-4.6\times10^{-3}$. The thin-wall estimate derived in Sec.~\ref{sec:discussion} (dashed) follows it closely. The negative part (orange) has a sharp V shape with its vertex at $\alpha=0$, where it coincides with the GR value $-1$, and its two arms fall steeply and almost symmetrically, reaching about $-27$ at $\alpha=-10^{-2}$ and $-29$ at $\alpha=+10^{-2}$. The widening gap between the two curves is the positive matter energy that the redistribution creates alongside the additional negative energy.

Three conclusions can be drawn. The first is that no value of $\alpha$ removes the need for negative matter energy density as measured by Eulerian observers. On the axis of motion $\rhoGR=0$ and $\rhoM=-\rhofR$, and since $\rhofR$ takes both signs there, $\rhoM$ is negative somewhere for every $\alpha\neq0$. For $\alpha=0$ we recover the GR distribution, which is negative everywhere on the wall.

The second conclusion is that the sign of $\alpha$ decides where the exotic matter sits. For $\alpha>0$ the deep negative layer of $\rhofR$ at the wall makes the matter energy density \emph{positive} on the wall itself, as seen in Fig.~\ref{fig:matter}(a). The curvature sector then provides all of the negative energy required there, and more. The price is that matter with negative energy density is needed in the shells immediately inside and outside the wall, where $\rhofR>0$. For $\alpha<0$ the situation is reversed: the wall becomes more strongly exotic, and the flanking shells carry positive matter energy.

The third conclusion is that the gross amount of exotic matter grows with $|\alpha|$, even when the net amount decreases. Because $\rhofR$ is linear in $\alpha$, the net matter energy is exactly linear as well,
\begin{equation}
E_M=E_{\rm GR}-E_{f(R)}\simeq-0.2233-48.75\,\alpha,\label{eq:EMnum}
\end{equation}
and it becomes positive for $\alpha<-4.58\times10^{-3}$. A positive net energy does not, however, mean that the bubble can be supported by ordinary matter. For $\alpha=-10^{-2}$ the net energy is $+0.26$, but this is the small difference between $+6.27$ of positive and $-6.01$ of negative matter energy, the latter being 27 times the GR requirement. More generally, $|E_M^-|$ is essentially minimal in GR. A very small negative coupling, $\alpha\simeq-4\times10^{-6}$, lowers it by only $0.04\%$, and once $|\alpha|\gtrsim10^{-4}$ it grows linearly with $|\alpha|$ for either sign. The peak negative density can be reduced slightly with a small positive coupling, from $-0.159$ in GR to $-0.136$ at $\alpha\simeq1.2\times10^{-4}$. This, however, increases the total amount of negative energy by about 16\%. Redistribution can therefore move the exotic matter around and change the sign of the net energy, but it cannot reduce the amount of exotic matter appreciably.

\begin{table}[t]
\caption{Matter energy budget of the Alcubierre bubble with $\Rb=1$, $\sigma=8$, $v_s=1$ ($G=c=1$): net matter energy $E_M$, its negative and positive parts $E_M^{\mp}$, and the minimum and maximum of $\rhoM$ on the slice $t=0$, for several values of $\alpha$ in units of $\Rb^2$.}
\label{tab:budget}
\begin{ruledtabular}
\begin{tabular}{rrrrrr}
$\alpha$ & $E_M$ & $E_M^-$ & $E_M^+$ & $\min\rhoM$ & $\max\rhoM$\\
\hline
$0$ & $-0.223$ & $-0.223$ & $0$ & $-0.159$ & $0$\\
$+10^{-4}$ & $-0.228$ & $-0.250$ & $0.022$ & $-0.140$ & $0.144$\\
$-10^{-4}$ & $-0.218$ & $-0.247$ & $0.029$ & $-0.179$ & $0.111$\\
$+10^{-3}$ & $-0.272$ & $-0.739$ & $0.467$ & $-1.11$ & $1.44$\\
$-10^{-3}$ & $-0.175$ & $-0.733$ & $0.559$ & $-1.44$ & $1.11$\\
$+5\times10^{-3}$ & $-0.467$ & $-3.27$ & $2.80$ & $-5.55$ & $7.19$\\
$-5\times10^{-3}$ & $+0.020$ & $-3.07$ & $3.09$ & $-7.19$ & $5.55$\\
$+10^{-2}$ & $-0.711$ & $-6.45$ & $5.74$ & $-11.1$ & $14.4$\\
$-10^{-2}$ & $+0.264$ & $-6.01$ & $6.27$ & $-14.4$ & $11.1$\\
\end{tabular}
\end{ruledtabular}
\end{table}

\section{Admissible couplings, scaling laws, and physical scales}\label{sec:discussion}

The results above were obtained for one set of bubble parameters. To see which combination of parameters controls them, we consider the thin-wall limit $\sigma\Rb\gg1$, in which $h$ is approximately a step function smoothed over a width $\sigma^{-1}$. The GR energy then follows from integrating Eq.~\eqref{eq:rhoGR} over angles and over the wall, using $\int h'^2dr_s\simeq\sigma/3$:
\begin{equation}
E_{\rm GR}\simeq-\frac{v_s^2\,\sigma\,\Rb^2}{36\,G}.\label{eq:EGRthin}
\end{equation}
For $\sigma=8$ this gives $-0.222$, within 0.5\% of the exact value. In the curvature energy, the leading terms of $\mathcal{B}$ are of order $\sigma^4$ and the wall volume is of order $\Rb^2/\sigma$. Evaluating the resulting integrals over the $\tanh$ profile yields
\begin{equation}
E_{f(R)}\simeq\frac{43}{525}\,\frac{\alpha\,v_s^4\,\sigma^3\,\Rb^2}{G}.\label{eq:EfRthin}
\end{equation}
We confirmed the coefficient numerically by evaluating the exact integrals for $\sigma\Rb=4$ to $64$. They approach Eq.~\eqref{eq:EfRthin} from above, and the thin-wall value lies 14\% below the exact result at $\sigma\Rb=8$. Together these give
\begin{equation}
E_M\simeq-\frac{v_s^2\sigma\Rb^2}{36\,G}\left[1+\frac{516}{175}\,\alpha v_s^2\sigma^2\right].\label{eq:EMthin}
\end{equation}
The bubble radius drops out of the relative correction. The effect of the quadratic term on the energy budget is controlled by the dimensionless combination $\lambda\equiv\alpha v_s^2\sigma^2$, that is, by the coupling measured in units of the squared wall thickness, weighted by $v_s^2$. In the thin-wall limit the net matter energy changes sign at $\lambda\simeq-175/516\simeq-0.34$; for $\sigma=8$ the exact value is $\lambda=-0.29$.

The local redistribution is controlled by a slightly different combination. The peak of $|\rhofR|$ comes from the Laplacian term and scales as $|\alpha|v_s^2\sigma^4$, while the peak of $|\rhoGR|$ scales as $v_s^2\sigma^2$. Numerically, $\max|\rhofR|/\max|\rhoGR|\simeq140\,|\alpha|\sigma^2$, nearly independent of the bubble speed and independent of $\Rb$ in the thin-wall limit. The curvature sector therefore reshapes the matter distribution once
\begin{equation}
|\alpha|\,\sigma^2\gtrsim7\times10^{-3},\label{eq:localcond}
\end{equation}
which reproduces the threshold $|\alpha|\sim10^{-4}\Rb^2$ found above for $\sigma=8$. This condition has a direct physical interpretation. The quadratic model contains an additional scalar degree of freedom, the scalaron, with mass $m^2=1/(6\alpha)$ about flat space and Compton wavelength $\ell=\sqrt{6\alpha}$~\cite{SotiriouFaraoni,DeFeliceTsujikawa}. Since $\alpha\sigma^2=(\sigma\ell)^2/6$, Eq.~\eqref{eq:localcond} states that the curvature corrections matter once the scalaron's Compton wavelength is no longer small compared with the thickness of the bubble wall.

Not every value of $\alpha$ is admissible. The effective gravitational coupling of $f(R)$ gravity is $G/F$, and $F=1+2\alpha R$ must remain positive to avoid a ghostlike graviton~\cite{SotiriouFaraoni,DeFeliceTsujikawa}. In the thin-wall limit the Ricci scalar of the bubble ranges from $-0.48\,v_s^2\sigma^2$ to $+0.62\,v_s^2\sigma^2$, so $F>0$ throughout the bubble requires $-0.81\lesssim\lambda\lesssim1.04$. For $\sigma=8$ and $v_s=1$ this is $-1.3\times10^{-2}\lesssim\alpha\lesssim1.6\times10^{-2}$, which is why we restricted the analysis to $|\alpha|\le1.2\times10^{-2}$; couplings of order unity would leave the domain in which the theory is well defined. In addition, the scalaron is tachyonic unless $f''(R)=2\alpha>0$, the sign also required for Starobinsky inflation~\cite{Starobinsky80,DeFeliceTsujikawa}. The regime in which the net matter energy of the bubble becomes positive, $\lambda\lesssim-0.3$, thus lies on the unstable side and close to the edge of the ghost-free range. Although the net matter energy can become positive for sufficiently negative $\alpha$, this occurs on the tachyonically unstable branch of the quadratic theory and therefore does not constitute a physically viable elimination of exotic matter; moreover, even there the gross negative matter energy is many times larger than in GR. For the stable sign, $\alpha>0$, the curvature sector always makes the net matter energy more negative. Energy conditions for $f(R)$ gravity have also been formulated for homogeneous and isotropic cosmologies, where they translate into bounds on the parameters of specific models~\cite{SantosEC}. Such bounds constrain the theory on cosmological scales, but they say nothing about whether a particular, strongly curved and inhomogeneous configuration such as a warp bubble satisfies the energy conditions; the present analysis shows that it does not.

Finally, it is instructive to restore physical units. With $c^4/G\simeq1.2\times10^{44}$\,J\,m$^{-1}$, Eq.~\eqref{eq:EGRthin} gives, for a bubble of radius $\Rb=100$\,m with $\sigma\Rb=8$ moving at $v_s=c$, a total negative energy of order $3\times10^{45}$\,J, or about $10^{-2}M_\odot c^2$. For this bubble, Eq.~\eqref{eq:localcond} requires $\alpha\gtrsim1$\,m$^2$ for the curvature corrections to matter. Laboratory tests of the inverse-square law constrain the Starobinsky coupling to $\alpha\lesssim10^{-10}$--$10^{-9}$\,m$^2$~\cite{NafJetzer,BerryGair}, so for macroscopic bubbles with smooth walls the corrections are utterly negligible and the GR analysis applies unchanged. Conversely, with $\alpha$ at the laboratory bound, the corrections become important only for $\sigma^{-1}\lesssim0.1$--$0.4$\,mm. The quantum-inequality analysis of Pfenning and Ford requires walls only a few hundred Planck lengths thick~\cite{PfenningFord}. Taken at face value, such walls give $|\lambda|\gg1$ for any coupling that is not extraordinarily small, so that $F$ changes sign inside the wall and the quadratic theory cannot be treated as a small correction to GR there. A consistent treatment of such thin-walled bubbles in Starobinsky gravity would therefore have to include the scalaron as a dynamical field. It cannot be reduced to the perturbative redistribution discussed here.

\section{Conclusions}\label{sec:conclusion}

We have studied the energy needed to support an Alcubierre warp bubble in metric $f(R)$ gravity, focusing on the Starobinsky model $f(R)=R+\alpha R^2$. Because the warp geometry is prescribed, the Einstein tensor is the same as in GR, and so is the total effective energy density seen by Eulerian observers. We showed that this total is exactly Alcubierre's expression for any shape function, any bubble trajectory, and any $f(R)$. Modified gravity therefore cannot change the total; it only redistributes it between matter and geometry according to $\rhoM=\rhoGR-\rhofR$.

For the Starobinsky model we derived the closed-form expression~\eqref{eq:rhofR} for the curvature-induced energy density and its fully expanded form, Eqs.~\eqref{eq:rhofRexpanded}--\eqref{eq:Bexp}, and verified both against an independent evaluation of the curvature. The expression is exactly linear in $\alpha$. It contains a total-divergence term proportional to $v_s^2$, which dominates locally but moves energy around without changing its integral, and terms proportional to $v_s^4$, which determine the integrated curvature energy. For Alcubierre's parameters the curvature-induced density is sign-indefinite and, per unit coupling, about four orders of magnitude larger than the GR density. It controls the matter distribution once $|\alpha|\sigma^2\gtrsim7\times10^{-3}$, that is, once the scalaron's Compton wavelength is no longer small compared with the wall thickness.

No value of $\alpha$ removes the need for negative matter energy density as measured by Eulerian observers. For $\alpha>0$ the bubble wall itself can be supported by positive energy density, but exotic matter appears in shells on either side of it; for $\alpha<0$ the wall becomes more exotic. The total amount of negative matter energy is essentially minimal in GR and grows linearly with $|\alpha|$ for either sign. The net matter energy, which behaves as $E_M\propto-[1+(516/175)\,\alpha v_s^2\sigma^2]$ in the thin-wall limit, becomes positive only for $\alpha v_s^2\sigma^2\lesssim-0.3$. This happens at the sign of $\alpha$ for which the scalaron is tachyonic and close to the point where the effective gravitational coupling changes sign, so it is not a physically viable route to a positive-energy warp drive. For couplings allowed by laboratory tests, the corrections are negligible for macroscopic bubbles with smooth walls. They become large only for walls so thin that the quadratic theory can no longer be treated as a small correction to GR. In short, quadratic curvature corrections change how much exotic matter a warp bubble needs and where it sits, but not whether it is needed.

Several extensions suggest themselves. The method applies unchanged to other warp geometries, such as Nat\'ario's zero-expansion drive and the positive-energy soliton constructions~\cite{Natario,Lentz,Bobrick,FellHeisenberg}, and to other $f(R)$ models. Our statements concern the Eulerian energy density $T^{(M)}_{\mu\nu}n^\mu n^\nu$; a complete analysis of the energy conditions requires the pressures and energy fluxes of $T^{(M)}_{\mu\nu}$, contracted with arbitrary timelike vectors $u^\mu$ and null vectors $k^\mu$. Finally, for walls thin enough to bring the scalaron into play, the geometry itself should be solved for in the full theory rather than prescribed.

\begin{acknowledgments}
M.U. acknowledges Prof.~P.~Senthilkumaran, Singular Optics Lab, Optics and Photonics Centre, Indian Institute of Technology Delhi, for his constant support and encouragement of his research activities.
\end{acknowledgments}

\end{document}